\documentclass[preprint,12pt,authoryear,nopreprintline]{elsarticle}
\usepackage[a4paper,left=27mm,right=27mm,top=24mm,bottom=25mm]{geometry}
\usepackage{graphicx,booktabs,array,amsmath,amssymb,float,xurl}
\usepackage[hidelinks]{hyperref}
\hypersetup{pdftitle={uTECH-Link: Transferable Road-Link Speed Estimation Across Cities Using Spatial Neighborhood and Temporal Information},pdfauthor={Cafer Avci, Yashwanth Vadlamudi, Changlin Huang, Gabriela Fite, Dekai Huang, Alireza Yazdiani, Tianle Pang and H. Oliver Gao}}
\begin{document}
\begin{frontmatter}
\title{uTECH-Link: Transferable Road-Link Speed Estimation Across Cities Using Spatial Neighborhood and Temporal Information}
\author[1]{Cafer Avci}
\author[2]{Yashwanth Vadlamudi}
\author[1]{Changlin Huang}
\author[2]{Gabriela Fite}
\author[1]{Dekai Huang}
\author[3]{Alireza Yazdiani}
\author[1]{Tianle Pang}
\author[1,4]{H. Oliver Gao\corref{cor1}}
\cortext[cor1]{Corresponding author. Email: hg55@cornell.edu}
\address[1]{Systems Engineering Program, Cornell University, Ithaca, NY 14853, USA}
\address[2]{College of Computing and Information Science, Cornell University, Ithaca, NY 14853, USA}
\address[3]{Department of Civil and Environmental Engineering, Cornell University, Ithaca, NY 14853, USA}
\address[4]{Center for Transportation, Environment, and Community Health (CTECH), Cornell University, Ithaca, NY 14853, USA}
\begin{abstract}
Estimating network-wide traffic speed profiles in cities with limited or unavailable traffic measurements remains a fundamental challenge for transportation modeling and planning. However, the geographic transferability of map-based speed estimators remains insufficiently understood. This paper presents uTECH-Link, a transferable learning framework that integrates road-level attributes, spatial neighborhood characteristics, and graph-based learning to estimate typical hourly traffic speed profiles across cities. The framework is evaluated using August 2024 speed profiles from 20 U.S. cities, comprising 94.6 million observed road segment--hour pairs, through leave-one-city-out validation. Two information scenarios are investigated: estimation from static map attributes alone and next-hour endpoint profile prediction given 12 preceding local profile values. Under the static scenario, incorporating upstream and downstream neighborhood characteristics into gradient-boosted decision trees reduces city-averaged mean absolute error and root mean squared error (RMSE) by 21.4\% and 19.5\%, respectively, with consistent improvements across all 20 cities. A controlled comparison with equal tree counts and source-city weights retains a 14.8\% RMSE reduction, indicating that neighborhood information primarily improves absolute speed estimation rather than within-day temporal variations. Under the second scenario, a residual graph attention network with long short-term memory achieves a city-averaged RMSE of 1.940~km/h on complete endpoint windows, compared with 1.946~km/h for persistence and 1.907~km/h for an exploratory linear correction. These findings clarify the predictive value and limitations of spatial and temporal information in transferable traffic speed modeling and establish a foundation for extending data-driven transportation modeling to cities without comprehensive traffic monitoring infrastructure.
\end{abstract}
\end{frontmatter}
\section{Introduction}
\label{sec:intro}

A transportation planner setting up a network simulation may have a street map and building footprints for a city but lack both a live speed feed and an archive of local speeds. A typical-day speed profile for each road segment would provide time-varying inputs for a planning scenario. A useful profile would capture both the road's usual speed and the hours when it slows down. A model can correctly assign a higher speed to a freeway than to a local street while missing the timing and depth of an afternoon slowdown. Our primary question is how well road characteristics, nearby buildings and road connectivity can recover those two aspects of the profile by transferring information from other cities.

This paper presents uTECH-Link within the urban Transportation, Environment, and Community Health (uTECH) modeling initiative \citep{lu2026utech}, a cross-city framework that uses neighborhood features and graph neural networks to estimate typical hourly road-link speeds from maps for cities without local traffic measurements. uTECH-Link has two components: neighborhood XGBoost, which estimates 24-hour segment profiles when no local speeds exist, and a GATv2--LSTM, which predicts the next hourly value at network endpoints when preceding profile values are available. We study two ways to estimate speeds in a city excluded from model fitting. For the primary task, the map supplies 17 road and building attributes for each road segment and identifies which segments connect. We summarize the mapped attributes of nearby segments along both directions of the graph, then fit a separate XGBoost ensemble for each of the 24 local hours. This allows two roads with similar posted limits, lengths and building counts to receive different profiles when their connected roads differ. Across 20 U.S. cities, we hold out each city's August 2024 traffic speeds and compare these estimates with the observations. Each observed hourly value is a mean across dates in that month. The resulting profiles could supply inputs to a planning simulation. Their effects on simulated travel times would require a downstream evaluation.

The secondary experiment evaluates the uTECH-Link spatiotemporal model when the preceding 12 hourly values of the target city's profile are available. Its GATv2--LSTM predicts the next value at each road-network endpoint. Each new window includes the latest available profile bin, so carrying that value forward is a feasible baseline under exactly the same information conditions. Averaging traffic observations across dates can smooth changes between neighboring hourly bins and favor persistence. We therefore evaluate both direct speed predictions and learned corrections to persistence against the observed next bin. This experiment tests completion of a typical-day profile at successive hours. Forecasting a particular future date would require date-specific observations.

\subsection{Related work}
\label{subsec:related-work}

\paragraph{Which speed can be estimated from a map?}
Road attributes can explain differences in usual speed even when they carry little information about the hour of a slowdown. In rural regions of Chile and Australia, \citet{Keller2020Rural} estimated mean segment speeds from OpenStreetMap attributes and tested on randomly held-out segments. \citet{Carrillo2025Downtown} used street-network geometry and topology to estimate a daily speed curve for each downtown area, fitting ten cities and validating on two others. The first study distinguishes individual roads, and the second distinguishes times of day in a new city. Our planning task requires an hourly profile for each individual road in a city with no local speed inputs.

Several urban studies recover finer spatial or temporal detail using local training data. \citet{Workman2020Imagery} combined overhead imagery, location and time to estimate New York City road speeds on held-out image tiles. In metropolitan Denver, \citet{Acharya2025OSM} estimated congested link speeds from transport infrastructure, land-use and demographic variables, then used those speeds to evaluate accessibility. In Berlin, \citet{Tang2026SpeedClasses} combined street-view images, map attributes and road connectivity to infer speed classes for unobserved roads in four periods of the day. \citet{Ludwig2023ORS} estimated hourly street speeds in ten cities, fitting city-specific XGBoost models to local Uber Movement speeds and comparing route travel times with the Google Routing API in three. Our evaluation withholds the entire target city's speed measurements during fitting and scores continuous segment speeds. Route travel time would require its own validation.

Cross-city transfer of link-speed profiles predates graph neural networks. \citet{Heinze2016SpeedTransfer} fitted speed models to Vienna taxi observations using posted speed limits, functional road class and time of day, then applied the Vienna fits to Linz and Lyon. This gives our road-class baseline a direct precedent. With 20 held-out cities in turn, we can test what mapped attributes and connectivity add beyond the source-city road-class profiles.

GTE-GC offers a more recent graph-based comparison. \citet{Shin2026GTEGC} estimated hourly segment speeds from network structure and land-use attributes using a contrastive objective. Their inductive experiment withheld target-network speeds across ten European cities. They also studied a transductive setting with observations on part of the network. Their target comprised 18 hourly bins spanning 05:00--23:00 on a typical weekday. Our 20-city study covers all 24 hours and pools all days of the week. We examine a simpler way to use the graph. Holding the tree estimator and its tuning rule fixed, we compare a segment's own mapped attributes with an expanded input that also summarizes connected roads. Separate scores for absolute speed and the centered daily profile distinguish errors in speed level from errors in the shape of the curve.

Some cross-city studies use target observations to adapt model parameters. RegionTrans matched regions across cities and used one or three days of target history in its crowd-flow experiments \citep{Wang2019CrossCity}. MetaST learned an initialization for target adaptation \citep{Yao2019}, and CrossTReS reweighted source regions before fine-tuning on the target \citep{Jin2022}. SFMGTL used semantic graphs at several spatial scales for taxi and bicycle demand in $1\times1$~km cells, with fine-tuning on target-city data \citep{Chen2024SFMGTL}. The distinction also matters for traffic speeds. \citet{Zhang2024} treated cities as federated clients and used three days of target-city measurements in training. FlashST kept the forecasting backbone fixed while fitting a prompt network to downstream data \citep{Li2024}.

\citet{Wang2023DomainGeneralization} define domain generalization as learning from source domains for use in a domain unseen during training. Both uTECH-Link tasks follow this protocol by holding out an entire city during fitting. At inference, the static task uses the held-out city's map attributes, while the rolling task also uses the preceding 12 hourly speed values from its typical-day profile.

When a network is partially observed, nearby measurements offer another source of information. \citet{Nie2023Kriging} reconstructed missing speeds using spatial proximity, temporal continuity and periodicity. MoGERNN predicted speeds at unobserved locations from measurements elsewhere in the network \citep{Zhou2025MoGERNN}. In Seoul, \citet{Nesa2024} used recent speeds on nearby roads to predict speed on a target road and examined how masking the neighbors affected its prediction. ImFCP studied directional traffic flow, coupling completion of incomplete observations with next-day prediction under random, block and periodic gaps \citep{Cao2025ImFCP}. These settings clarify the two ends of our comparison. The static task receives no speeds anywhere in the held-out city. In the rolling task we can identify exactly which evaluated endpoints have observations for their own twelve input hours and target hour.

DCRNN combines directed graph diffusion with a recurrent predictor \citep{Li2018}, STGCN uses spatial and temporal convolutions \citep{Yu2018}, and Graph WaveNet learns an adaptive adjacency matrix \citep{Wu2019}. The time represented by a prediction step matters when comparing these models. T-GCN evaluated speed forecasts at horizons of 15 to 60 minutes \citep{Zhao2020}. In GMAN's Bay Area speed experiment, one hour of readings supplied twelve five-minute forecasts \citep{Zheng2020}. Our twelve inputs span twelve hours of a typical day and produce one next-hour estimate at a time.

Network-specific information can also enter a model without a road adjacency matrix. STID combined location and calendar embeddings with an MLP on fixed-sensor benchmarks \citep{Shao2022STID}. A learned identifier for a training sensor has no direct counterpart at a new city's endpoint. \citet{Zhou2024Topology} trained a transformer with a graph-based teacher to capture speed patterns beyond the specified topology, testing on later observations in each network. Our temporal-only control can be evaluated directly on new endpoints. It receives the same recent speeds and static attributes as the full model, so its errors show what the recurrent encoder can recover without passing information between neighbors.

\subsection{Study contribution and research questions}
\label{subsec:questions}

The primary experiment tests whether mapped characteristics of connected roads improve hourly segment-speed estimates beyond the focal road's own characteristics. We compare focal-road and neighborhood XGBoost with simple source profiles and static graph models on the same held-out cities. Matched fits also quantify the sensitivity of selected estimators to invalid posted limits and to building attributes. A second evaluation tests next-hour prediction at endpoints when preceding local profile values are available. Within each comparison and scoring population, the methods are evaluated on the same eligible observations. A cumulative training experiment tracks next-hour error as additional source cities enter training.

\begin{enumerate}
  \item With all local speeds withheld, how much do the mapped attributes of connected roads add to estimates of absolute hourly segment speed? How accurately do the estimators capture variation around a road's daily mean? How sensitive are the estimates to invalid speed limits and to the inclusion of building attributes?
  \item With the preceding 12 local profile values available, how do direct and residual GATv2--LSTM models compare with persistence for the next hour? How does accuracy change with temporal-only and speed-only controls?
  \item How does error evolve as cities are added to the direct next-hour GATv2--LSTM's cumulative training sequence and the remaining cities form the test set? How does the trained model compare with simple baselines evaluated on that same changing test population?
\end{enumerate}

\section{Traffic observations and prediction targets}
\label{sec:data}

\subsection{Monthly traffic profiles and static attributes}
TomTom Traffic Stats area reports supply the road geometries, segment identifiers, speed limits, functional road classes, lengths, hourly arithmetic mean speeds (\texttt{averageSpeed}) and sample counts (\texttt{sampleSize} in our exports).\footnote{TomTom Traffic Stats, \href{https://docs.tomtom.com/traffic-stats/documentation/api/area-analysis}{Area Analysis API} and \href{https://docs.tomtom.com/traffic-stats/documentation/user-guide/output-results/area-full-report-results}{Area full report results}.} All 20 archived jobs specify kilometers and the city's time zone. Each report covers 1--31 August 2024 and groups observations from all seven days of the week into 24 one-hour bins. For example, the 08:00 value summarizes observations between 08:00 and 09:00 across the reporting period. The data contain one set of 24 values per road. Day-specific variation in the timing or severity of congestion is lost in that aggregation. Across the 20 study areas in Table~\ref{tab:rolling-cities}, 3,970,118 distinct TomTom segment records (\texttt{newSegmentId}) give 95,282,832 potential segment--hour labels. Opposite directions of a physical road can have separate identifiers. A label is observed if its average speed is finite and its reported sample count is positive. This rule retains measured zeros and yields 94,577,791 observed segment--hours.

We calculated built-environment attributes from Overture Maps building footprints, release 2026-10-21.0.\footnote{Overture Maps Foundation, \href{https://docs.overturemaps.org/guides/buildings/}{Buildings Guide} and \href{https://docs.overturemaps.org/blog/2026/10/21/release-notes/}{release notes for 21 October 2026}.} Each segment's polyline centroid was transformed to local UTM coordinates and buffered by 50~m. Intersecting footprints were counted once per segment and building identifier. The 17 static inputs comprise the speed limit, road class, segment length, straight-line distance in local UTM coordinates from its centroid to the designated city center, building count, mean available positive building height, and eleven counts by recorded building subtype. These subtypes are residential, commercial, industrial, agricultural, education, medical, entertainment, religious, civic, service and transportation. A footprint with an unknown subtype contributes to the overall count. A zero subtype count can reflect incomplete classification. Thus the subtype variables describe recorded buildings near a road and provide only a proxy for surrounding land use. The later building snapshot makes this a retrospective spatial analysis of the 2024 traffic profiles.

TomTom's functional road class (FRC) codes describe network importance.\footnote{TomTom Traffic Stats, \href{https://docs.tomtom.com/traffic-stats/documentation/product-information/faq}{functional road class definitions}.} In the supplied segment cohort, classes 0 through 4 respectively cover freeways, major national or interregional roads, other major roads, secondary roads and local connecting roads. The five classes contain 136,651, 253,640, 687,593, 1,305,826 and 1,586,408 segment records, respectively. We retained all exported classes. Codes 5--8 do not occur in these records. The extracts do not establish which additional roads might have been excluded when the provider jobs were ordered.

\subsection{Two spatial representations}
\begin{figure}[!htbp]
\centering
\includegraphics[width=\linewidth]{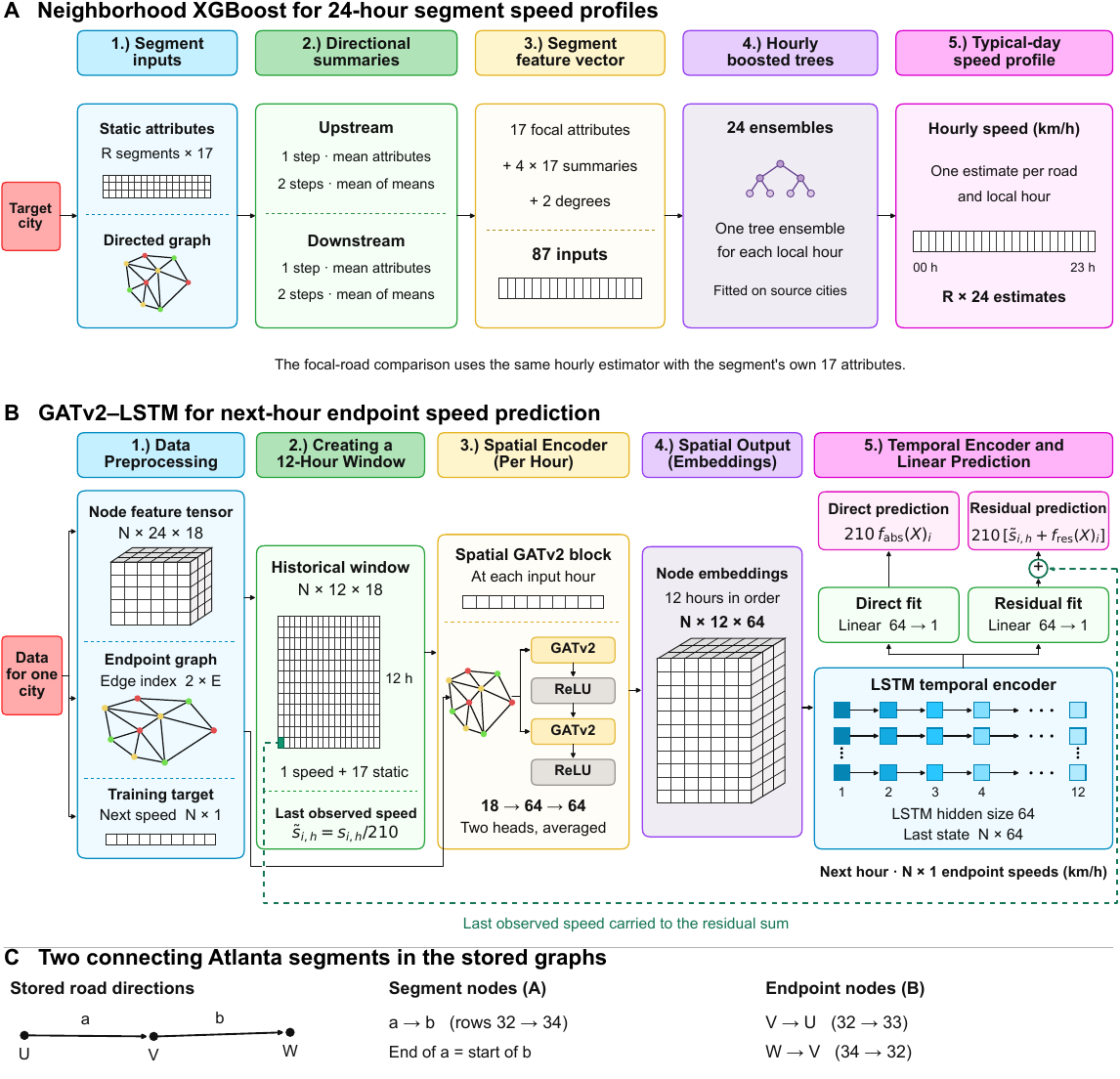}
\caption{The two uTECH-Link prediction tasks. (A) Neighborhood XGBoost combines each segment's 17 mapped attributes with 68 directional summaries, its in-degree and its out-degree. Each of 24 hour-specific ensembles uses these 87 inputs to estimate one hourly speed for each of $R$ segments. (B) GATv2--LSTM uses a 12-hour window to predict the next speed at each of $N$ endpoints. The direct and residual networks start from identical weights and are trained separately. The dashed green arrow adds the last observed normalized speed to the learned correction. The factor of 210 converts both outputs to km/h. (C) Two segments from Atlanta report 7352414 illustrate the stored edges. Neighborhood XGBoost uses the stored segment edges directly. Only the GATv2 graph attention layers add self-loops. Segments $a$ and $b$ occupy rows 32 and 34 of the segment array and positions 33 and 35 of the GeoJSON feature list, whose first entry holds report metadata. Both numberings start at zero.}
\label{fig:architecture}
\end{figure}

The primary experiment retains one prediction unit per road segment. Its directed graph connects segment $a$ to segment $b$ where the end of $a$ coincides with the start of $b$. The secondary rolling experiment uses the terminal coordinate of a segment's stored polyline as its prediction key. Segments sharing that endpoint contribute to the arithmetic mean speed for that endpoint and hour. Static attributes are the first available value for each field among records sharing the key. The directed endpoint graph contains distinct edges from segment end to segment start where both endpoints have retained node identifiers. Figure~\ref{fig:architecture}C illustrates the two edge conventions. Both graphs use stored coordinate order and exact endpoint matches. They represent geometric connectivity, which can differ from permitted turning movements. Across the 190 city pairs we found no shared exact segment ID, prediction endpoint or ordered endpoint pair.

\begin{figure}[tbp]
\centering
\includegraphics[width=.96\linewidth]{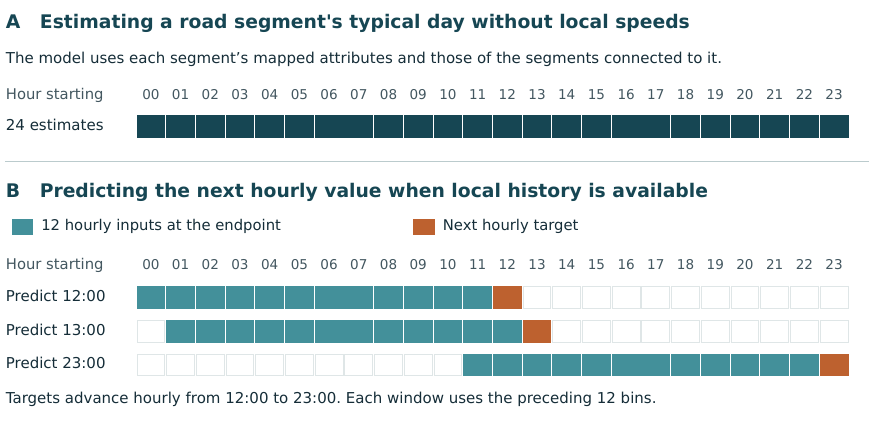}
\caption{Information available in a held-out city. (A) Neighborhood XGBoost estimates the 24 hourly speeds of a segment from its mapped attributes and those of connected segments. (B) At each endpoint, the rolling models use the preceding 12 profile bins to predict the next bin. Hours refer to local time on the typical day.}
\label{fig:tasks}
\end{figure}

For the static task, the output for segment $j$ is the vector $(s_{j,0},\ldots,s_{j,23})$ of its 24 typical hourly speeds in km/h (Figure~\ref{fig:tasks}A). The estimator receives only the static attributes and, where required, the segment graph. Target-city speed, sample counts and observation flags are excluded from prediction. The flags determine which labels enter evaluation. The cohort consists of segments represented in the traffic extraction, so withholding local speeds tests a defined information condition on those roads.

For the rolling task, let $s_{i,h}$ denote speed at endpoint $i$ in the hour starting at $h$. The window whose last available bin starts at $h$ comprises $s_{i,h-11},\ldots,s_{i,h}$ and the endpoint's static attributes. The target is $s_{i,h+1}$. For $h=11,\ldots,22$, this yields 12 non-wrapping windows with target bins starting at 12:00 through 23:00 (Figure~\ref{fig:tasks}B). At each new origin the latest available profile value enters the window. Across 2,447,132 endpoints, there are 29,365,584 endpoint--target pairs. During preparation, missing endpoint means are forward-filled in hour order, then any remaining missing entries are set to zero. Finite exported values, including values attached to a zero sample count, are retained in the all-window array. We separately flag a window as \emph{complete} only if all contributing raw segment observations are valid for each of its 12 input bins and its target. This restriction applies to the evaluated endpoint. Neighboring endpoints can still carry filled inputs.

For example, Atlanta report 7352414 contains two segments ending at V, segment $a$ in Figure~\ref{fig:architecture}C and the reverse of segment $b$. They occupy GeoJSON positions 33 and 36 (segment-array rows 32 and 35). Their first input window covers the bins starting at 00:00 through 11:00 and targets the bin starting at 12:00 local time. In the 11:00 bin their reported mean speeds were 63.6 and 59.2~km/h. The endpoint input was their unweighted mean, 61.4~km/h. In the noon bin the corresponding speeds were 61.8 and 58.4~km/h, giving a target of 60.1~km/h. Both segments had observations in all 13 bins of this window. Persistence consequently had an absolute error of 1.3~km/h at this endpoint.

\begin{table}[H]
\centering
\caption{Preprocessing and evaluation rules for the two prediction tasks. Each segment has 17 mapped road and building attributes. The neighborhood XGBoost expands them to 87 features. Road-only controls use four focal attributes. The complete-window rule applies to the evaluated endpoint.}
\label{tab:preprocessing}
\small
\setlength{\tabcolsep}{3pt}
\begin{tabular}{@{}>{\raggedright\arraybackslash}p{.18\linewidth}>{\raggedright\arraybackslash}p{.365\linewidth}>{\raggedright\arraybackslash}p{.395\linewidth}@{}}
\toprule
Step & Static 24-hour profile & Rolling next hour\\
\midrule
Key and target & Segment ID and 24 separate hourly speed labels & Shared terminal coordinate and next endpoint mean speed\\
Static inputs & Per segment. In screened fits, replace negative posted limits using source cities. Standardize ridge and neural inputs using source-city moments & First available value per field at each endpoint. Set nonfinite entries to zero and standardize within each city\\
Speed inputs & None from the target city & Preceding 12 endpoint means. Forward-fill in time, then set remaining missing values to zero\\
Scored targets & Finite speed and positive sample count. Shape analysis requires all 24 bins & All 12 possible target hours per endpoint, or restrict to windows with valid inputs and target across every contributing segment\\
Aggregation & Equal weight per city & Equal weight per city for geographical holdouts. Pool pairs for the cumulative experiment\\
\bottomrule
\end{tabular}
\end{table}

\section{Models and evaluation}
\label{sec:method}
\subsection{Estimating 24-hour segment profiles from map attributes}
We compare focal-road and neighborhood XGBoost to measure what connected roads add to a segment's own 17 attributes. Let $X_i$ denote these attributes for segment $i$, let $U(i)$ contain the segments whose stored direction leads into $i$, and let $D(i)$ contain the segments to which $i$ leads. Repeated edges count once. For either direction $V\in\{U,D\}$, we compute a vector $m_V(i)$ by averaging $X_j$ over $j\in V(i)$. We then average the available $m_V(j)$ over $j\in V(i)$ to obtain $q_V(i)$. Thus a two-step summary averages intermediate segment means. A segment reachable by more than one path can contribute more than once. Empty neighborhoods have missing summaries. The focal-road model receives $X_i$ alone. The neighborhood model receives
\begin{equation}
   [X_i,\;m_U(i),\;q_U(i),\;m_D(i),\;q_D(i),\;|U(i)|,\;|D(i)|],
   \label{eq:neighbors}
\end{equation}
giving $17+4\times17+2=87$ features. This construction uses the held-out city's mapped attributes and directed connections. One XGBoost ensemble per hour estimates speed in km/h \citep{ChenGuestrin2016}. Previous applications used tree ensembles to estimate street speeds with local observations \citep{Ludwig2023ORS,Acharya2025OSM}.

In each of 20 outer folds, the next city in alphabetical order after the held-out city, wrapping at the end of the list, serves as source validation. The remaining 18 cities supply the initial fit. Negative posted speed limits are replaced with a value computed from the fitting cities. Source validation selects the boosting budget, after which the estimators are refitted on all 19 source cities. The held-out city's speed labels and observation flags enter only at scoring.

For the hour-specific comparison, we used two variants of the same algorithm. The hour-specific implementation fits histogram-based boosted trees to squared error, assigns unit weight to each observed segment--hour and assigns missing labels zero weight. It monitors validation-city MAE separately at each hour and refits each ensemble for the selected number of rounds. The archived city scores include the average of those 24 round counts for each variant. Per-hour trajectories and the original command-line settings are unavailable. We therefore distinguish these results from the independently specified smaller-budget comparison below.

For the static controls with the smaller tree budget, we fitted XGBoost 3.1.2 on observed hourly speeds, giving each fitting city equal total weight at each hour. Trees used a maximum depth of six, a learning rate of 0.1, up to 128 histogram bins and all available roads and features. One round count per fold was selected from 16, 32 and 64 by minimizing the source validation city's observed squared error across hours. We applied the same feature-screening, selection and refit procedure to the focal and expanded neighborhood designs. Supplementary Tables~S13a and~S13b give the settings and validation scores for the focal-feature controls. In these fits, negative limits were replaced by the mean of the fitting cities' mean nonnegative limits. Other missing static entries retained the original zero fill.

Two reference profiles estimate the source hourly mean and the source road-class hourly mean, giving equal weight to fitting cities with observations in each group. An unseen class--hour combination uses the source hourly mean. Ridge regression fits a separate model for each hour with an unpenalized intercept and a penalty selected from $\{10^{-4},10^{-2},1\}$. Ridge and the neural controls standardize the inputs using moments from the fitting cities with equal weight per city. The multilayer perceptron (MLP) uses two 64-unit dense layers with rectified linear activations and a 24-speed linear output. The static GATv2 control with a linear output maps two single-head, 64-channel graph attention layers with self-loops and rectified linear activations to 24 hourly speeds \citep{Brody2022}.

The static GATv2 control with an LSTM decoder uses the same two-layer segment encoder. A linear layer projects each segment representation to eight dimensions. At hour $h$, these features and $\sin(2\pi h/24),\cos(2\pi h/24)$ enter a unidirectional LSTM \citep{Hochreiter1997}. Starting from zero states, a shared linear readout maps each 16-dimensional hidden state to one speed. The network has 13,209 parameters. Speed is divided by 210 for the observed-hour loss and predictions are converted back to km/h. Neural training uses Adam at 0.001 and one update per source city per epoch. We select the epoch with the lowest validation-city observed-speed RMSE, up to 30 epochs with a patience of five epochs, then refit on the 19 source cities.

We evaluate two paired input changes. First, we compare full-feature ridge, MLP and direct GATv2 fits with and without screening negative speed limits. Second, we fit ridge, MLP, direct GATv2 and XGBoost using only posted speed limit, functional road class, segment length and distance to the city center. The full input adds 13 building attributes. The road-only GATv2 retains the same directed edges. Both sensitivity analyses keep target identifiers, hours, observation masks, seeds and source-validation cities fixed.

For the two reference profiles, ridge, MLP and GATv2 in the original-input implementation, shifting every speed in a synthetic held-out city by 1,234~km/h and changing its observation mask left predictions and selection metadata unchanged. We separately checked the screened estimators on Miami's full road graph. Using only static attributes, edges and the saved model parameters, a CPU implementation reproduced the saved predictions for ridge, MLP, GATv2 and XGBoost with both four and 17 features. The maximum discrepancy was below 0.0001~km/h for each of the eight fits over all 257,977 segments and 24 hours. In Atlanta and Columbus, a second CPU evaluation applied the original neighborhood feature functions and the saved 17- and 87-feature tree ensembles from the smaller-budget comparison. All 13,957,824 hourly predictions agreed with the stored GPU predictions to within 0.0001~km/h, including the Columbus segment with a negative recorded limit.

\subsection{Rolling next-hour prediction}
Figure~\ref{fig:architecture}B shows the rolling GATv2--LSTM. A 12-hour window from the city's typical-day endpoint profiles gives the encoder an $N\times12\times18$ input, where $N$ is the number of retained endpoints. Speed occupies one channel and the 17 static features repeat at every input hour. Speeds are divided by 210 during modeling and converted back to km/h once for scoring. For the endpoint models, each city standardizes its own static attributes, including the held-out city's covariates. Missing or nonfinite static inputs are set to zero before standardization. The fixed speed divisor uses no fitted target-city speed statistic.

At each input hour, the two GATv2 layers \citep{Brody2022} add self-loops to the stored endpoint edges for attention. Each layer averages two attention heads, uses 64 hidden channels and applies a rectified linear activation. For each endpoint, a 64-unit long short-term memory (LSTM) network \citep{Hochreiter1997} processes the resulting sequence of 12 embeddings. A linear head maps the final state to one speed value. The full network has 55,233 trainable parameters. For the temporal-only control, an LSTM reads the same 18 channels directly at each endpoint (21,569 parameters). For the speed-only control, the two graph layers and recurrence are retained and the static input channels are removed.

The rolling experiment uses the same 20 outer test cities. In the full-model and component comparison, the other 19 cities supply training windows for ten fixed epochs. Each city contributes all 12 windows in order, with one Adam update per full-graph window and learning rate 0.002. Training minimizes mean squared error on all endpoint targets in the window. The limit of 16 windows per city per epoch is inactive because each city supplies 12. The fixed final checkpoint is scored on both the all-window and complete-window sets. Persistence carries forward $s_{i,h}$, the one-step last-observation benchmark described by \citet{Hyndman2006Accuracy}. The moving mean predicts the arithmetic mean of the preceding 12 values. Both use precisely the histories available to the neural models. We also evaluated an exploratory linear residual autoregression. Its predictors are an intercept and the 11 earlier speeds expressed as deviations from the last input speed, scaled by 10~km/h. A ridge penalty of $10^{-4}$ applies only to the slopes. Source-city mean squared errors receive equal weight across the 19 training cities. The fitted correction is added to the last speed.

To test whether the network benefits from carrying the current speed level directly into the output, we trained two networks of identical architecture on the same graph, covariates and input history $X$. Each network has its own parameter vector. Let $\tilde{s}_{i,h}=s_{i,h}/210$ denote normalized speed. The two heads predict
\begin{equation}
 \widehat{\tilde{s}}^{\,\mathrm{abs}}_{i,h+1}=f_{\theta_{\mathrm{abs}}}(X)_i,\qquad
 \widehat{\tilde{s}}^{\,\mathrm{res}}_{i,h+1}=\tilde{s}_{i,h}+f_{\theta_{\mathrm{res}}}(X)_i .
 \label{eq:residual}
\end{equation}
The networks are optimized separately. Both start from identical parameter values with a zero-initialized linear head. Their initial predictions are therefore zero and persistence, respectively. In each outer fold, the next city in alphabetical order, wrapping from the last to the first city, supplies source validation. Both networks fit the other 18 cities for ten epochs, using only complete own-endpoint windows in the loss. City and window orders are shuffled identically for the two arms. Each arm takes 216 optimizer steps per epoch. We select one shared epoch minimizing the mean of the two models' complete-window validation RMSEs and evaluate those weights on the held-out target. Selected epochs range from 8 to 10. This paired protocol fixes training exposure and selection for the comparison in Eq.~\ref{eq:residual}. It differs from the 19-source component comparison in masking, initialization, order and validation.

\subsection{Cumulative source-city experiment}
The source-city scaling experiment uses the absolute-output GATv2--LSTM for next-hour endpoint prediction and a fixed sequence of 20 cities. At stage $k=1,\ldots,19$, the first $k$ cities supply five additional epochs, and the remaining $20-k$ cities supply the test windows. Each city provides 12 windows per epoch, below the limit of 32. Both the model parameters and the Adam optimizer state carry forward. Each stage adds $5\times12k$ updates, giving 11,400 in total. The two untrained history baselines use the same endpoints and hours as the trained model at each stage. Section~\ref{sec:scaling-results} also follows the one city held out throughout the sequence.

\subsection{Scoring and implementation}
\label{sec:setup}
Supplementary Table~S10 lists each report identifier, time zone, map version, city center, projection, graph size and observed segment-hour count. Table~\ref{tab:preprocessing} summarizes the rules used to construct the inputs and scoring populations. For eligible targets $y$ and predictions $\hat y$, we report mean absolute error (MAE), root mean squared error (RMSE), both in km/h, and $R^2=1-\sum(y-\hat y)^2/\sum(y-\bar y)^2$. \citet{Roberts2017CV} discuss how the unit held out should reflect where a model will be applied when observations are spatially dependent. Our unit is a whole city because the intended use is prediction on a new network. We calculate each metric within a city and average equally over the 20 cities. Counts refer to eligible predictions. For the cumulative sequence, metrics pool the predictions over the remaining test cities at each stage. For conditional diagnostics we specify the pooling rule separately. All methods within a comparison use matched identifiers, times and masks. We score predictions as produced, including extreme values.

To separate road-specific level and shape for the static task, we also score complete 24-hour profiles after subtracting each road's daily mean from its observed profile and, independently, its predicted mean from its predicted profile. This evaluation requires the true daily mean only to calculate the diagnostic. To quantify the contribution of daily speed level on the same complete roads, let $e_{jh}=\hat{s}_{jh}-s_{jh}$ and let $\bar e_j$ be its mean over 24 hours. The road's mean squared error is $\bar e_j^2+24^{-1}\sum_h(e_{jh}-\bar e_j)^2$. The first term is squared error in the daily mean and the second is centered profile error. We average each term first across complete roads in a city and then across cities. The ordinary absolute-speed scores use all observed hours. The static neural fits and paired next-hour fits used PyTorch 2.8.0 and PyTorch Geometric 2.6.1. These and the smaller-budget XGBoost fits ran on an NVIDIA RTX 5090. Each neural experiment uses one seed setting (42). Held-out cities measure geographic variation, and the overlapping source sets across folds preclude treating them as independent training repetitions.

\section{Results}\label{sec:results}
\subsection{Estimating 24-hour road profiles without local speed observations (RQ1)}
\label{sec:static-results}

\begin{figure}[tbp]
\centering
\includegraphics[width=.96\linewidth]{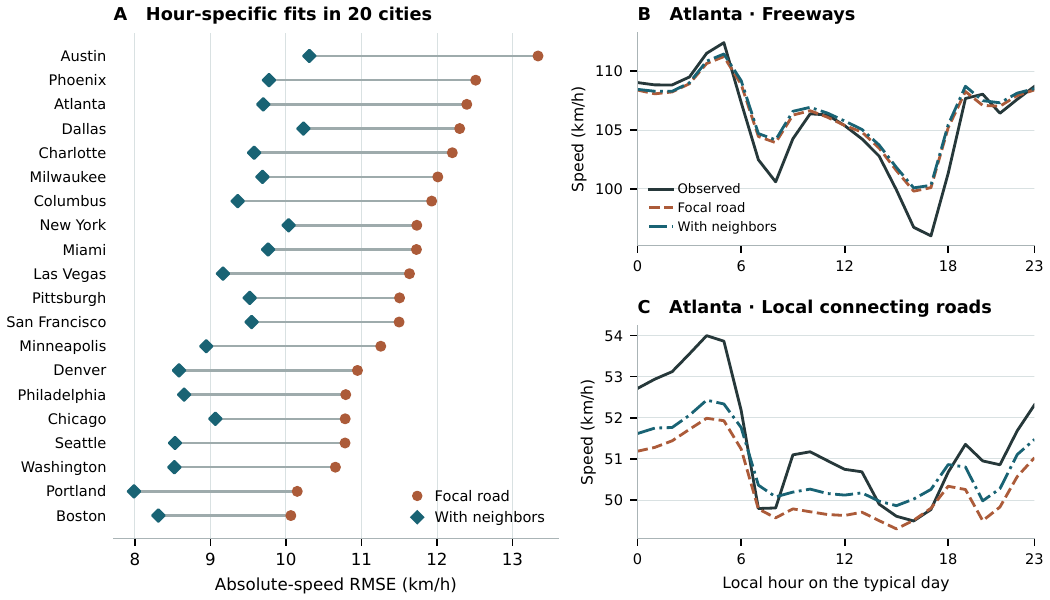}
\caption{(A) Focal-road and neighborhood XGBoost under hour-specific stopping. RMSE is calculated on the same observed road--hours in each city. Cities are ordered by focal-road RMSE. (B, C) Class-average hourly speeds on Atlanta freeways and local connecting roads. The observed curve is compared with estimates from the same two XGBoost designs, each fitted for 64 rounds per hour under the city-balanced protocol. The same 7,423 freeways and 97,417 local connecting roads contribute at all hours in their respective panels (Table~S21).}
\label{fig:neighborhood-errors}
\end{figure}

When local speeds were withheld, adding connected roads' map attributes to hourly XGBoost reduced city-averaged MAE from 8.952 to 7.039~km/h and RMSE from 11.511 to 9.264~km/h (Table~\ref{tab:static-level-shape}). The reductions were 21.4\% and 19.5\%, respectively, relative to the focal-road model fitted using the same hour-specific stopping rule. Mean city $R^2$ increased from 0.5834 to 0.7296. Both errors decreased in every city (Figure~\ref{fig:neighborhood-errors}A). The RMSE reduction ranged from 14.5\% in New York to 22.7\% in Austin. The scores cover 94,577,791 observed segment--hours under both input conditions (Supplementary Table~S19).

The selected number of trees increased in all 20 folds. Averaging the reported mean counts equally across cities gives 285 trees per hour for the focal-road models and 1,605 for the neighborhood models. These counts reflect separate stopping decisions for the same set of hours and validation cities. They do not amount to a fixed-capacity ablation. The source hourly profile had an RMSE of 18.406~km/h, the source road-class profile 14.649~km/h, and the static GATv2 with an LSTM decoder 11.852~km/h.

To test whether the absolute-speed gain persisted with a common, smaller tree budget, we compared both feature sets under the city-balanced objective and the same three candidate round counts. Both feature sets selected 64 rounds per hour in every fold. Mean city absolute-speed RMSE fell from 11.252 to 9.582~km/h (14.8\%), with lower RMSE in 20 cities. On complete roads, centered RMSE was 3.113~km/h with neighbors and 3.087~km/h with focal attributes only. Miami was the only city with lower centered RMSE under the neighborhood model. Centered MAE increased in all 20 cities. Supplementary Table~S20 gives the paired city scores. On these same complete roads, mean squared error in each road's daily mean fell by 35.56~$(\mathrm{km/h})^2$. Centered mean squared error increased by 0.16~$(\mathrm{km/h})^2$, giving a net reduction of 35.40~$(\mathrm{km/h})^2$ (Supplementary Table~S22).

The archived hour-specific runs supply absolute-speed metrics and no road-level predictions from which to reconstruct their centered scores. Among the smaller-budget focal-road and neural models, ridge and XGBoost had centered RMSEs of 3.086 and 3.087~km/h, respectively. Replacing the static GATv2's linear readout with an LSTM decoder reduced the standalone graph model's centered RMSE from 4.239 to 3.564~km/h, with improvements in 19 cities. Supplementary Tables~S11--S13 and~S18 report the corresponding city results and settings.

\begin{table}[!htbp]
\centering
\caption{Typical-day segment-speed estimates, averaged equally across 20 held-out cities. Absolute scores use 94,577,791 observed segment--hours. Shape scores use 3,885,540 complete road profiles, centering each predicted and observed profile separately. Errors are in km/h. Dashes indicate unavailable shape scores for the hour-specific fits.}
\label{tab:static-level-shape}
\small
\setlength{\tabcolsep}{4pt}
\begin{tabular}{@{}lrrrrrr@{}}
\toprule
 & \multicolumn{3}{c}{Absolute speed} & \multicolumn{3}{c}{Within-road shape} \\
\cmidrule(lr){2-4}\cmidrule(l){5-7}
Method & MAE & RMSE & $R^2$ & MAE & RMSE & $R^2$ \\
\midrule
Source hourly mean & 13.943 & 18.406 & $-0.0619$ & 2.172 & 3.233 & 0.2127 \\
Road-class hourly mean & 11.709 & 14.649 & 0.3215 & 2.086 & 3.107 & 0.2713 \\
Ridge regression & 9.787 & 12.545 & 0.5039 & 2.064 & 3.086 & 0.2810 \\
MLP & 9.525 & 12.299 & 0.5233 & 2.787 & 3.942 & $-0.1713$ \\
Static GATv2 (linear output) & 9.396 & 12.104 & 0.5379 & 3.028 & 4.239 & $-0.3549$ \\
Static GATv2 (LSTM decoder) & 9.223 & 11.852 & 0.5580 & 2.401 & 3.564 & 0.0401 \\
\midrule
\multicolumn{7}{@{}l}{XGBoost, source-city-balanced objective and one round count per fold}\\
Focal road (17 inputs) & 8.684 & 11.252 & 0.6027 & 2.080 & 3.087 & 0.2809 \\
With neighbors (87 inputs) & 7.314 & 9.582 & 0.7116 & 2.115 & 3.113 & 0.2675 \\
\midrule
\multicolumn{7}{@{}l}{XGBoost, observed segment--hour objective and hour-specific stopping}\\
Focal road (17 inputs) & 8.952 & 11.511 & 0.5834 & --- & --- & --- \\
With neighbors (87 inputs) & 7.039 & 9.264 & 0.7296 & --- & --- & --- \\
\bottomrule
\end{tabular}
\end{table}

In Atlanta, the smaller-budget neighborhood estimator and focal-road model both placed the class-average freeway minimum at 16:00, one hour before the observed minimum (Figure~\ref{fig:neighborhood-errors}B). The observed minimum was 96.0~km/h, compared with 99.8 and 100.1~km/h for the focal and neighborhood models, respectively. Both models also placed the minimum for local connecting roads an hour early (panel C). Their minimum speeds were 49.3 and 49.9~km/h, compared with 49.5~km/h observed. Thus even a lower citywide absolute error can coexist with an error in the timing and depth of a class-average slowdown.

Screening invalid posted limits changed the ranking of the linear-output GATv2 and the MLP. With the original 17 inputs, mean city RMSE was 12.556~km/h for GATv2 and 12.451~km/h for the MLP. With screened limits, these fell to 12.104 and 12.299~km/h, respectively. GATv2 had lower RMSE than the MLP in 19 cities after screening, compared with 14 cities using the original inputs. Ridge regression improved from 13.743 to 12.545~km/h, with lower RMSE in every city. These comparisons include identical observed road-hours and permit each estimator to select its hyperparameters on its source validation city (Supplementary Table~S16).

The screen replaced negative limits on eight Miami roads and one road each in Columbus and New York. With Miami held out, the 19 source cities supplied a replacement posted limit of 57.683~km/h. In Miami, the same 6,156,480 observed road-hours yielded a GATv2 RMSE of 17.467~km/h with the recorded limits and 12.498~km/h after screening. Sixty-eight errors of at least 100~km/h originally accounted for 49.1\% of the city's GATv2 squared error. After refitting, four errors met that threshold, accounting for 0.006\% of squared error. Across the 190 observed hours on the eight roads with negative limits, GATv2 RMSE fell from 2,203.49 to 21.03~km/h. On the other 6,156,290 observed road-hours it changed from 12.461 to 12.497~km/h. Thus a large change in the city average arose from a small, identifiable group of input records. Supplementary Tables~S14 and~S17 give the error distributions and the comparisons on identical road-hours.

To assess what the building data add, we repeated the ridge, MLP, linear-output GATv2 and XGBoost fits with only four road attributes, retaining the same screened limits and evaluation targets (Table~\ref{tab:static-urban-ablation}). For focal-road XGBoost, adding the 13 building attributes reduced absolute-speed RMSE from 11.620 to 11.252~km/h, with lower error in every city. Its centered RMSE changed from 3.093 to 3.087~km/h. The building attributes reduced absolute-speed RMSE by 0.345~km/h for ridge in the 20-city mean, with improvements in every city. The reduction for the MLP was 0.262~km/h with 15 cities improving. For GATv2, the mean reduction was 0.047~km/h, although only nine cities improved. Building inputs also increased GATv2's centered RMSE from 3.636 to 4.239~km/h. The 64-round candidate was selected in 16 road-only XGBoost folds and the 32-round candidate in the other four. The input comparison therefore includes retuning on the same source-validation city for each feature set.

\begin{table}[!htbp]
\centering
\caption{Effect of adding building attributes for four individual estimators in the same 20 held-out cities. Full fits use four road attributes and 13 building attributes. Road-only fits use the four road attributes. All fits apply the same speed-limit screen. RMSE values (km/h) are equal-city means on the populations in Table~\ref{tab:static-level-shape}. A positive $\Delta$ (road-only minus full RMSE) favors the full model. Wins count cities with lower absolute-speed RMSE for the full model. The static GATv2 uses its linear output layer. The XGBoost fits use focal-road attributes.}
\label{tab:static-urban-ablation}
\small
\setlength{\tabcolsep}{4pt}
\begin{tabular}{@{}lrrrrrrr@{}}
\toprule
 & \multicolumn{4}{c}{Absolute speed RMSE} & \multicolumn{3}{c}{Within-road shape RMSE} \\
\cmidrule(lr){2-5}\cmidrule(l){6-8}
Method & Full & Road-only & $\Delta$ & Wins & Full & Road-only & $\Delta$ \\
\midrule
Ridge regression & 12.545 & 12.890 & $+0.345$ & 20/20 & 3.086 & 3.104 & $+0.018$ \\
MLP & 12.299 & 12.561 & $+0.262$ & 15/20 & 3.942 & 3.908 & $-0.034$ \\
Static GATv2 & 12.104 & 12.151 & $+0.047$ & 9/20 & 4.239 & 3.636 & $-0.603$ \\
Focal-road XGBoost & 11.252 & 11.620 & $+0.368$ & 20/20 & 3.087 & 3.093 & $+0.006$ \\
\bottomrule
\end{tabular}
\end{table}

\subsection{Rolling next-hour prediction with local speed history (RQ2)}
\label{sec:rolling-results}

At each prediction origin, the rolling task supplies the preceding 12 typical-day speed bins at the target endpoint. Persistence uses the most recent of these values as the next-hour estimate. It achieved an MAE of 1.111\,km/h and an RMSE of 1.946\,km/h on the 28,896,352 endpoint--hour predictions with complete observations for the endpoint's 12 inputs and target. This covers 98.4\% of the 29,365,584 candidate predictions. The fixed-epoch GATv2--LSTM trained on 19 source cities had an RMSE of 3.003\,km/h on these same observations and higher MAE and RMSE than persistence in every held-out city. Its $R^2$ of 0.9736 therefore coexists with substantial room for improvement against the last observed speed (Table~\ref{tab:rolling-main}). Supplementary Tables~S5 and~S6 give the city-level scores and hourly breakdowns.

\begin{table}[!htbp]
\centering
\caption{Rolling next-hour endpoint prediction across 20 held-out cities. MAE and RMSE are in km/h. Each entry averages city-level scores with equal weight. Complete windows require observations for all 13 values at the evaluated endpoint. The all-window set also admits endpoint--hours with incomplete observation support.}
\label{tab:rolling-main}
\small
\setlength{\tabcolsep}{4pt}
\begin{tabular}{@{}lrrr rrr@{}}
\toprule
& \multicolumn{3}{c}{Complete windows} & \multicolumn{3}{c}{All windows}\\
\cmidrule(lr){2-4}\cmidrule(l){5-7}
Method & MAE & RMSE & $R^2$ & MAE & RMSE & $R^2$\\
\midrule
\multicolumn{7}{@{}l}{\textit{History-based benchmarks}}\\
Persistence & 1.111 & 1.946 & 0.98890 & 1.160 & 2.289 & 0.98511\\
Past-12-hour mean & 2.630 & 4.094 & 0.94971 & 2.668 & 4.236 & 0.94817\\
Linear residual AR$^{a}$ & 1.107 & 1.907 & 0.98934 & 1.160 & 2.259 & 0.98547\\
\addlinespace
\multicolumn{7}{@{}l}{\textit{Fixed 10 epochs, 19 training cities}}\\
Full GATv2--LSTM & 2.108 & 3.003 & 0.97355 & 2.162 & 3.219 & 0.97066\\
LSTM, speed and static inputs & 2.631 & 3.308 & 0.96801 & 2.675 & 3.489 & 0.96556\\
GATv2--LSTM, speed only & 3.320 & 4.724 & 0.93515 & 3.368 & 4.871 & 0.93326\\
\addlinespace
\multicolumn{7}{@{}l}{\textit{Paired models, 18 training cities and one validation city}}\\
Absolute GATv2--LSTM & 2.079 & 3.009 & 0.97365 & 2.190 & 3.389 & 0.96769\\
Residual GATv2--LSTM & 1.130 & 1.940 & 0.98898 & 1.180 & 2.284 & 0.98517\\
\bottomrule
\end{tabular}
\par\smallskip
\begin{minipage}{0.98\linewidth}\footnotesize
$^{a}$Exploratory control fitted on 19 source cities. The fixed-epoch models used all training windows. The paired models used complete training windows and shared a checkpoint epoch selected on source validation. All methods within a scoring column share the same evaluation targets.
\end{minipage}
\end{table}

After ten fixed epochs, the GATv2--LSTM with speed and static inputs had 36.4\% lower complete-window RMSE than its speed-only counterpart. Its RMSE was 9.2\% lower than that of the LSTM with the same inputs, with lower error in 17 of 20 cities. The full graph and temporal-only models have 55,233 and 21,569 trainable parameters, respectively. Their difference in accuracy therefore includes a change in model capacity. Static context improved the graph model's next-hour speed estimate. Persistence had the lowest RMSE in this fixed-epoch comparison.

\begin{figure}[!htbp]
\centering
\includegraphics[width=\linewidth]{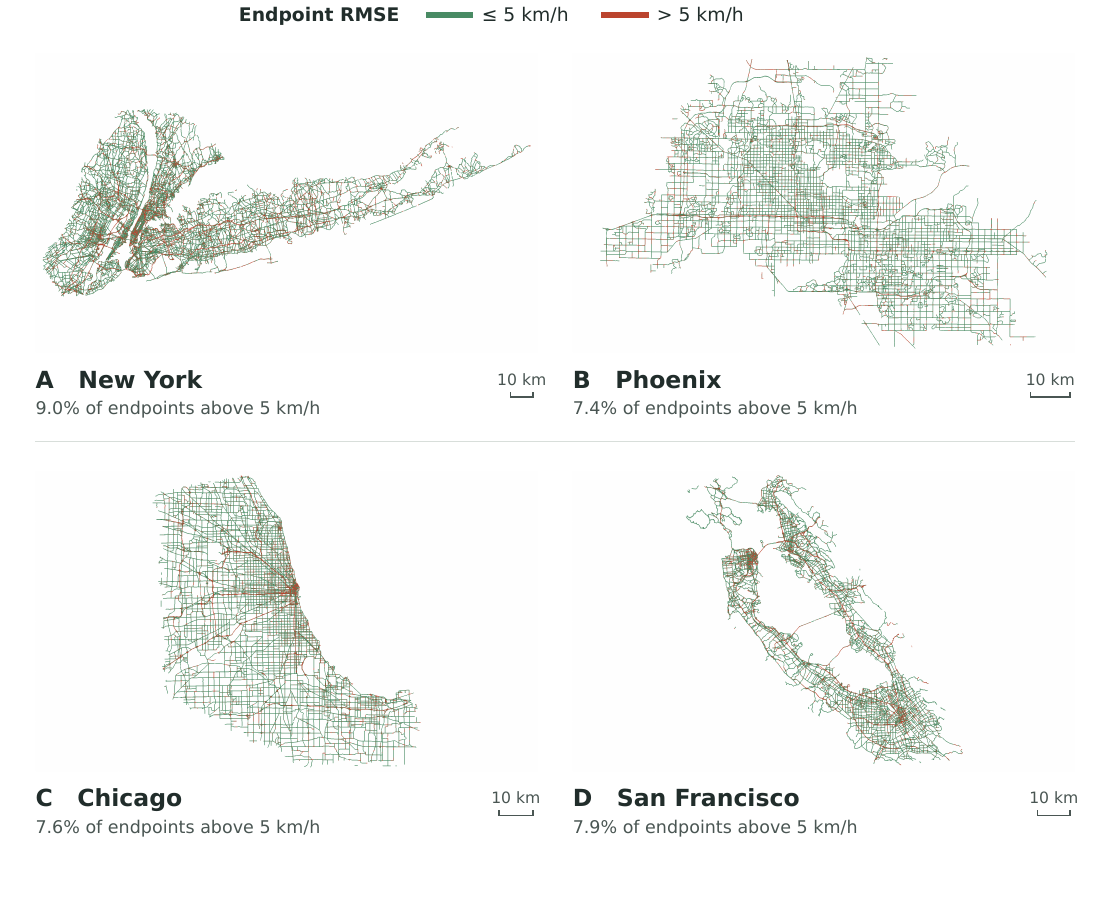}
\caption{Next-hour prediction error in New York, Phoenix, Chicago and San Francisco. For each panel, the full GATv2--LSTM was trained for ten epochs on the other 19 cities. Each mapped segment takes the RMSE at the terminal coordinate of its stored polyline over the available complete one-step windows (up to 12 target hours, 12:00--23:00 local time on the typical day). Directed segments ending at the same endpoint share its score. Green denotes RMSE at or below 5\,km/h and red denotes RMSE above 5\,km/h. Percentages count endpoints with at least one complete window once each.}
\label{fig:rolling-error-maps}
\end{figure}

Figure~\ref{fig:rolling-error-maps} locates the errors of this fixed-epoch model within four of the held-out cities. The city-level RMSE in Table~\ref{tab:rolling-cities} weights each complete endpoint--hour equally. The maps give each scored endpoint one value. Endpoint RMSE exceeded 5\,km/h at 9.0\% of scored endpoints in New York, 7.4\% in Phoenix, 7.6\% in Chicago and 7.9\% in San Francisco.

Adding the last observed speed to the output of a matched GATv2--LSTM reduced RMSE from 3.009 to 1.940\,km/h and MAE from 2.079 to 1.130\,km/h. All 20 cities favored the residual model on both metrics. Relative to persistence, its RMSE fell by 0.00665\,km/h (0.34\%, 14 of 20 cities improved), while MAE rose by 0.01912\,km/h (1.72\%, seven cities improved). Boston showed the largest RMSE reduction, 0.039\,km/h, and Las Vegas the largest increase, 0.019\,km/h (Table~\ref{tab:rolling-cities}). Including filled windows preserved the direction of this trade-off. An exploratory 12-coefficient linear autoregression using speed history alone reached 1.907\,km/h on complete windows, 2.04\% below persistence. Its 19-source fit used a different sample and optimization procedure from the paired neural fits. The absolute-to-residual neural comparison provides the controlled test of the output parameterization.

\begin{table}[!htbp]
\centering
\caption{Next-hour RMSE (km/h) by held-out city on complete windows. Fixed denotes the GATv2--LSTM fitted for ten epochs on 19 source cities. Absolute and residual denote the two separately trained GATv2--LSTM fits in the paired comparison. $\Delta$ is residual minus persistence, calculated before rounding.}
\label{tab:rolling-cities}
\small
\setlength{\tabcolsep}{4pt}
\begin{tabular}{@{}lrrrrrr@{}}
\toprule
City & Pairs & Persistence & Fixed & Absolute & Residual & $\Delta$\\
\midrule
Atlanta & 1,636,613 & 2.285 & 3.179 & 3.149 & 2.272 & -0.013 \\
Austin & 791,449 & 2.324 & 3.256 & 3.326 & 2.310 & -0.014 \\
Boston & 753,786 & 1.852 & 3.140 & 2.842 & 1.813 & -0.039 \\
Charlotte & 523,424 & 2.131 & 3.330 & 3.045 & 2.137 & +0.006 \\
Chicago & 2,059,024 & 1.696 & 2.957 & 2.692 & 1.696 & -0.001 \\
Columbus & 430,564 & 1.919 & 2.812 & 2.969 & 1.907 & -0.012 \\
Dallas & 3,716,745 & 2.336 & 3.273 & 3.339 & 2.330 & -0.006 \\
Denver & 1,382,186 & 2.108 & 3.117 & 3.111 & 2.105 & -0.003 \\
Las Vegas & 878,581 & 1.964 & 3.101 & 3.130 & 1.983 & +0.019 \\
Miami & 2,129,864 & 2.303 & 3.365 & 3.371 & 2.279 & -0.024 \\
Milwaukee & 890,582 & 1.763 & 2.828 & 3.092 & 1.755 & -0.008 \\
Minneapolis & 1,293,626 & 1.816 & 2.780 & 3.160 & 1.817 & +0.001 \\
New York & 3,334,684 & 1.759 & 3.075 & 3.082 & 1.739 & -0.020 \\
Philadelphia & 1,180,085 & 1.695 & 2.739 & 2.812 & 1.676 & -0.019 \\
Phoenix & 2,006,138 & 1.893 & 2.934 & 2.948 & 1.910 & +0.017 \\
Pittsburgh & 449,082 & 1.647 & 2.799 & 2.765 & 1.648 & +0.001 \\
Portland & 867,404 & 1.713 & 2.807 & 2.820 & 1.712 & -0.001 \\
San Francisco & 1,628,590 & 2.153 & 3.001 & 3.012 & 2.141 & -0.012 \\
Seattle & 1,556,398 & 1.814 & 2.716 & 2.768 & 1.803 & -0.011 \\
Washington & 1,387,527 & 1.759 & 2.857 & 2.742 & 1.766 & +0.007 \\
\midrule
City mean & & 1.946 & 3.003 & 3.009 & 1.940 & $-0.007$\\
\bottomrule
\end{tabular}
\end{table}

Across complete windows pooled over cities, 62.8\% of targets differed from the latest observation by less than 1\,km/h and 85.6\% by less than 2\,km/h. For changes below 0.5\,km/h, persistence had an RMSE 0.263\,km/h and the fixed full graph model 2.484\,km/h. For changes of at least 10\,km/h, their RMSEs were 15.945 and 14.441\,km/h, respectively. These larger changes accounted for only 162,944 windows (0.56\%). The magnitude of the change is known only after observing the target, so this grouping describes error patterns retrospectively. In the fixed full model, persistent over- or underestimation of individual endpoint speeds accounted for 60.8\% of pooled squared error on complete windows, as measured by each endpoint's mean signed error across its available target hours (Supplementary Tables~S7a and~S7c).

Across all windows, the fixed full graph model had equal-city RMSEs of 4.62 and 2.86\,km/h at endpoints assigned functional road classes 0 and 3, compared with 4.38 and 1.77\,km/h for persistence. For endpoints with nearby residential buildings, the corresponding errors were 2.85 and 1.76\,km/h (7,170,216 predictions). For the agricultural building group they were 8.77 and 2.05\,km/h (19,032 predictions). The Las Vegas agricultural group contained only three endpoints and 36 predictions, yielding a full-model $R^2$ of $-4.56$. The building groups can overlap. Their different representation across cities limits interpretation of category contrasts as effects of land use (Supplementary Table~S7b).

\subsection{Error along a sequence of additional source cities (RQ3)}
\label{sec:scaling-results}

\begin{figure}[tbp]
\centering
\includegraphics[width=\linewidth]{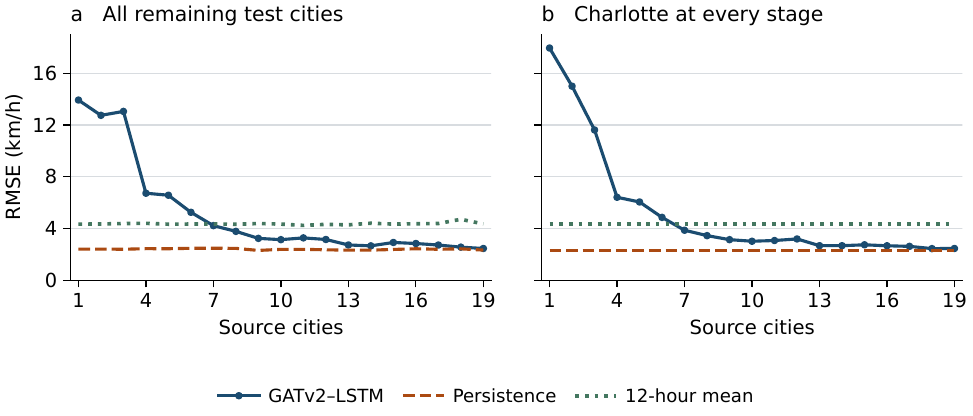}
\caption{Rolling next-hour RMSE for the absolute-output GATv2--LSTM, persistence and the 12-hour mean. Panel (a) pools all endpoint--hour pairs in the remaining test cities, whose number falls from 19 to one. Panel (b) follows the same 530,748 endpoint--hour pairs in Charlotte. The model and optimizer carry forward as each source city is added, with five more epochs at each stage. All three methods use the same targets within a stage.}
\label{fig:source-scaling}
\end{figure}

Along the cumulative training sequence, pooled RMSE for the absolute-output GATv2--LSTM fell from 13.919~km/h at the one-city stage to 2.448~km/h at the 19-city stage (Figure~\ref{fig:source-scaling}a). At stage~7, this model first achieved lower RMSE than the 12-hour mean (4.212 versus 4.343~km/h). Persistence maintained lower MAE and RMSE at every stage. At the final stage, the model MAE was 1.652~km/h, compared with 1.250~km/h for persistence. The corresponding RMSEs were 2.448 and 2.322~km/h.

Charlotte was the only city held out at every stage. Supplementary Table~S8 gives scores for both evaluation populations at each stage. On this fixed population, model RMSE fell from 17.940~km/h to 2.436~km/h at stage~18 and then rose to 2.448~km/h at stage~19 (Figure~\ref{fig:source-scaling}b). Persistence scored 2.322~km/h throughout. Thus some of the overall decline also occurred on unchanged test targets. Training exposure grew at the same time. With twelve window updates per source city per epoch, the first stage used 60 optimizer updates and the final model had accumulated 11,400. The observed trajectory describes performance under this particular training schedule. Isolating the contribution of city diversity would require a common test set, matched numbers of training examples and updates, and multiple source-city subsets.

\section{Discussion}
\label{sec:discussion}

\subsection{What can a map tell us about a daily speed profile?}
Under hour-specific stopping, neighborhood XGBoost achieved lower absolute-speed error than focal-road XGBoost in every city. The size of the improvement varied with geography. For example, mean city MAE fell by 21.4\%, while the reduction in New York was 15.3\%. A pooled percentage across all segment--hours would give greater weight to larger cities. The estimates here describe the average held-out city.

Tree ensembles have also been effective when fitted to locally available speeds in Denver and in a ten-city study \citep{Acharya2025OSM,Ludwig2023ORS}. Here, estimates for a held-out city use only its static mapping data. Nearby roads can share a functional role or form a transition between urban environments. A summary of their attributes can distinguish segments with similar local properties. These predictive comparisons do not identify a traffic mechanism or the effect of changing a particular road.

At a broader geographic scale, \citet{Akbar2023Mobility} found that differences in uncongested travel speed explained more of the speed variation across 180 Indian cities than did differences in congestion. In the separate city-balanced comparison, mean centered RMSE was 0.026~km/h higher with neighborhood attributes. Absolute-speed accuracy and the timing of deviations around each road's mean therefore require separate evaluation. For each complete segment profile, we center the observations and predictions separately on their own 24-hour typical-day means. Those means include slow hours. The centered score measures error in the hourly pattern, while estimating delay would require a reference for uncongested travel.

The road-only fits help interpret the association between nearby buildings and speed. For the smaller-budget focal-road XGBoost, the additional building attributes reduced absolute-speed RMSE in every city, while their average effect on centered RMSE was only 0.006~km/h. The GATv2 model with a linear output layer showed a smaller absolute-speed gain on average and higher centered error after the building features were added. These matched fits quantify the value of the building covariates for the estimators tested. To separate the contribution of buildings in the neighborhood summaries, the neighborhood estimator would need to be refitted with road-only attributes at both focal and neighboring segments.

Miami illustrates why a model's mean absolute error and its RMSE can give different impressions. Replacing invalid speed limits during training and inference prevented extreme errors on the affected roads. The reduction in city-level GATv2 RMSE was primarily attributable to these roads. The architecture still permits negative outputs, and screening posted limits does not guarantee physically plausible speed estimates on every road. The rolling analysis retained its original endpoint preprocessing, which includes seven endpoint covariate vectors with negative recorded speed limits.

The 24 hourly speed estimates could provide time-dependent inputs for transportation network simulations. \citet{Xu2024} released a static assignment dataset for 20 U.S. cities, using origin--destination demand and road networks to generate link flows, speeds and densities, with travel times and speeds used for validation. \citet{Mahajan2023} used link speed as an input, transferring a model from Paris to Madrid to estimate flow. Here the quantity validated is the hourly segment speed itself. To establish a benefit for simulated travel times or route choices, the profiles would need to be tested against independent journey data.

\subsection{What transfers when preceding profile values are available?}
The test endpoint's own preceding speed provides a strong reference in the rolling experiment. For these monthly aggregated profiles, the preceding hour usually gives a close estimate of the next speed. Across all windows pooled over the 20 cities, 2.56\% of the sum of squared deviations from the overall target mean arose from variation across the 12 hours within endpoints. Differences between endpoint means accounted for the rest. The dominance of between-endpoint variation helps explain why the fixed graph model achieves a high pooled $R^2$ of 0.9716 despite having a higher RMSE than persistence in every city.

The forecast horizon affects the interpretation of this comparison. \citet{Hadry2025Hold} predicted speed relative to a reference speed and carried the latest ratio forward for four hours. The error of this benchmark grew with lead time in their horizon comparison. Our rolling window advances by one hour at each forecast origin, so the benchmark uses the latest available profile bin each time. In the complete-window analysis, that bin is always supported by observations. Its persistence score therefore answers a different question from a four-hour forecast issued at one time.

The available history also limits which benchmarks we can test. For traffic flow, \citet{Guo2019} combined recent observations with measurements from corresponding times on previous days and weeks. Our August profiles pool observations across dates into one mean speed per endpoint and hour of day wherever measurements are available. Without separate records for individual dates, we cannot test whether speeds at the same hour yesterday or a week earlier would improve on the last-hour persistence forecast.

Evaluation on the source cities provides further insight into this performance gap. We evaluated three prespecified fixed-epoch networks on each of their 19 source cities after training. Persistence had lower MAE and RMSE in all 57 comparisons. The difficulty of predicting the absolute speed level thus also occurs in cities used during training. In all 20 folds, the online training loss was still falling between epochs nine and ten. Whether a larger training budget would reduce prediction error on held-out cities remains open. In the paired experiment, the selected epoch reached the ten-epoch limit in 11 folds.

\citet{Boutsikaris2026Residual} compared direct forecasts with corrections to an anchor that blends the latest observation and a historical time-of-day profile. Their model learns the blend separately for each forecast lead. Our paired experiment fixes the anchor at the last hourly value and tests on a city excluded from fitting. Formulating the prediction as a residual correction to the last speed substantially reduces prediction error compared with the paired absolute-output network. The difference between the residual model and persistence is considerably smaller and depends on the evaluation metric. A linear correction using only local history achieved a lower RMSE. A model intended for large departures would need to identify those departures \emph{before} the next measurement is available. Performance conditional on an observed large change cannot establish that capability. Appendix~\ref{app:common15} also shows that the ranking of the graph and temporal-only models depends on the input tables and source cohort.

The rolling residual model produced 8,340 slightly negative predictions on the all-window set (minimum $-0.149$~km/h). None occurred on complete windows.

\subsection{Scope of the evidence}
Geographic transfer can also be tested with dated observations. \citet{Mallick2021TLDCRNN} transferred highway speed predictors between the San Francisco and Los Angeles regions, using twelve five-minute readings to forecast the following hour. The extended Traffic4cast challenge provided an hour of gridded traffic history for cases in two cities withheld from training \citep{Eichenberger2022Traffic4cast}. Our holdouts test transfer to a new city using one month of typical-day profiles. Aggregation removes the date labels needed to distinguish recurring slowdowns from possible effects of incidents or roadworks. Testing a future date or an operational routing decision would require date-specific traffic observations and an outcome measured at that decision. The selected roads also have traffic records for evaluation. Performance on roads with no historical coverage at all remains unknown. The difference in acquisition dates between the traffic and building datasets adds a further limit to temporal interpretation.

For each fold of the static comparison, the same alphabetically selected validation city is used for both feature sets. A common model-selection rule permits different selected tree counts. The comparison measures the performance of the resulting fitted procedures. The second procedure selected the same 64 rounds for both models in all folds, so the absolute-error gain persisted with the tree count held fixed. Neither comparison separates the individual contributions of direction, depth or degree. A model with rewired connections could test which gains depend on the observed connectivity. Replication in cities outside this panel would test whether they transfer to other types of road network.

The evaluation uses one neural training seed and a single source-validation city per fold where validation is used. The number of cities with lower error describes the geographic consistency of the improvements. Additional seeds and validation splits are especially important for the small residual--persistence difference. Restricting to complete endpoint windows addresses the observation status of the evaluated history and target, while missing data at neighboring nodes and spatially clustered gaps require separate tests. Both the 17- and 87-feature XGBoost fits selected the largest round count under the smaller budget in every fold. Rankings describe the tuning budgets examined here. Correlations between the road and building attributes also limit interpretation of individual features. The static GATv2 and MLP have different parameterizations. In the rolling experiment, the GATv2--LSTM and temporal-only LSTM also have different capacities. Capacity-matched self-loop and rewired-graph controls, together with a same-cohort comparison to a static estimator such as GTE-GC, would more directly test the value of connectivity. The cumulative city sequence also changes training exposure. Attribution to source-city diversity requires matched budgets and multiple source sets.

\section{Conclusions}
\label{sec:conclusions}
Addressing the first research question, supplying hourly XGBoost models with the attributes of connected roads reduced absolute-speed error in all 20 held-out cities. With hour-specific stopping, mean city RMSE fell from 11.511 to 9.264~km/h and mean city MAE from 8.952 to 7.039~km/h. This comparison concerns typical hourly speeds aggregated over one month. In the city-balanced comparison, the neighborhood model's absolute RMSE was 9.582~km/h and its centered RMSE was 3.113~km/h. The focal-road model attained 11.252 and 3.087~km/h, respectively. The building-attribute control improved focal-road XGBoost's absolute-speed RMSE in all 20 cities. In Miami, screening invalid limits materially affected the linear-output GATv2 on the affected roads.

With preceding endpoint profile values available, persistence had lower MAE and RMSE than the fixed-epoch GATv2--LSTM in all 20 cities. In the paired experiment, the residual GATv2--LSTM had lower error than the separately trained direct model. The residual model achieved a mean RMSE of 1.940~km/h, compared with 1.946~km/h for persistence, a reduction of approximately 0.007~km/h based on unrounded scores. Its MAE was higher, and an exploratory linear correction achieved the lowest complete-window RMSE of 1.907~km/h. Along the direct next-hour GATv2--LSTM's cumulative training sequence, prediction error decreased overall for both the remaining test cities and Charlotte, the continuously held-out city. Persistence retained lower error at every stage of the pooled comparison. Static features can supply typical speed estimates when an analyst lacks local speed observations. When the preceding hourly profile value is available, persistence provides a strong benchmark for the next endpoint speed.
 
\section*{Data availability and supplementary materials}
The traffic profiles originate from commercial TomTom Traffic Stats area reports. The building inputs come from the Overture Maps release identified in Section~\ref{sec:data}. Supplementary Tables S1--S10 document the original-input static comparison, rolling experiments, scoring populations, model selection and city inventory. Tables S11--S17 report the matched static controls, source-selected hyperparameters, hourly estimates and the Miami error analysis. Table~S18 gives the static GATv2's LSTM-decoder results, and Table~S19 gives paired city scores and the mean boosting rounds used in the hour-specific neighborhood comparison. Tables~S20--S22 cover the city-balanced neighborhood comparisons, Atlanta road-class curves and complete-road decomposition of squared error. The supplementary tables are distributed with the manuscript. The underlying traffic measurements are available through TomTom Traffic Stats, subject to the provider's licensing and access conditions.

\appendix
\setcounter{table}{0}
\renewcommand*{\theHtable}{appendix.\arabic{table}}
\section{Sensitivity of next-hour endpoint predictions to source cities and static inputs}
\label{app:common15}

An alternative set of premerged traffic and context tables was available for 15 of the 20 cities. The five cities outside this subset were Chicago, Dallas, Miami, New York and Phoenix. This allowed us to hold the evaluation targets fixed while changing the training and data-preparation conditions. In the 15-city configuration, each neural model trained on the other 14 cities using the premerged features. We compared its scores with those of the 19-source fixed-epoch models in Table~\ref{tab:rolling-main}, restricted to exactly the same 15 held-out cities. The endpoint identities, hourly targets and counts agreed across the two configurations. The two history-only benchmarks consequently yielded the same scores (Table~\ref{tab:common15}).

\begin{table}[!htbp]
\centering
\caption{Sensitivity of next-hour prediction on the same 15 target cities. Each configuration scores the same 15,890,340 endpoint--hour pairs from all windows. Entries are equal-city means. MAE and RMSE are in km/h.}
\label{tab:common15}
\small
\setlength{\tabcolsep}{5pt}
\begin{tabular}{@{}lrrr rrr@{}}
\toprule
& \multicolumn{3}{c}{Premerged, 14 sources} & \multicolumn{3}{c}{Uniform inputs, 19 sources}\\
\cmidrule(lr){2-4}\cmidrule(l){5-7}
Method & MAE & RMSE & $R^2$ & MAE & RMSE & $R^2$\\
\midrule
Persistence & 1.142 & 2.263 & 0.98541 & 1.142 & 2.263 & 0.98541\\
Past-12-hour mean & 2.636 & 4.207 & 0.94835 & 2.636 & 4.207 & 0.94835\\
Full GATv2--LSTM & 2.498 & 3.695 & 0.96128 & 2.128 & 3.170 & 0.97135\\
LSTM, speed and static inputs & 1.927 & 3.027 & 0.97375 & 2.660 & 3.466 & 0.96581\\
\bottomrule
\end{tabular}
\end{table}

The ordering of the neural models reversed across configurations. With premerged features, the LSTM had lower RMSE than the full graph model in all 15 cities. With uniform inputs and 19 training cities, the full graph model had lower RMSE in 12 of the same 15 cities. The full model's mean RMSE fell by 0.524\,km/h, while the LSTM's rose by 0.439\,km/h. The source pool, static features, sequence of training examples and numerical execution changed together. This comparison establishes the sensitivity of the graph-versus-LSTM ranking across these conditions. Persistence had lower mean RMSE than either neural model in both configurations.

\section*{CRediT authorship contribution statement}
\textbf{Cafer Avci:} Conceptualization; Data curation; Methodology; Project administration; Software; Supervision; Writing -- review and editing. \textbf{Yashwanth Vadlamudi:} Methodology; Software; Writing -- original draft. \textbf{Changlin Huang:} Methodology; Software; Writing -- original draft. \textbf{Gabriela Fite:} Methodology; Software; Writing -- original draft. \textbf{Dekai Huang:} Methodology; Data curation; Writing -- original draft. \textbf{Alireza Yazdiani:} Writing -- review and editing. \textbf{Tianle Pang:} Methodology; Data curation; Writing -- original draft. \textbf{H. Oliver Gao:} Resources; Funding acquisition; Writing -- review and editing.
\section*{Declaration of competing interest}
The authors declare that they have no known competing
financial interests or personal relationships that
could have appeared to influence the work reported
in this paper.
\section*{Declaration of generative AI and AI-assisted technologies in the manuscript preparation process}
During the preparation of this work, the authors used large language models (LLMs) to assist with drafting and revising manuscript text, cross-checking sources and transferring recorded experimental results into tables. After using these tools, the authors reviewed and edited the content as needed and take full responsibility for the content of the published article.
\begingroup
\small
\setlength{\bibsep}{0pt plus .5pt}

\endgroup


\begin{thebibliography}{99}

\bibitem[Acharya et al., 2025]{Acharya2025OSM}
Acharya, S., Garikapati, V. M., Allen, M., Lyu, M., Hoehne, C., Sharda, S., \& Fitzgerald, R. (2025).
Enriching OpenStreetMap network data for transportation applications: Insights into the impact of urban congestion on accessibility.
\textit{Journal of Transport Geography, 123}, 104096.
\url{https://doi.org/10.1016/j.jtrangeo.2024.104096}.

\bibitem[Akbar et al., 2023]{Akbar2023Mobility}
Akbar, P., Couture, V., Duranton, G., \& Storeygard, A. (2023). Mobility and Congestion in Urban India.
\textit{American Economic Review}, 113(4), 1083--1111. \url{https://doi.org/10.1257/aer.20181662}.

\bibitem[Boutsikaris et al., 2026]{Boutsikaris2026Residual}
Boutsikaris, L., Katrilakas, G., Tsadiras, A., Samaras, S., \& Topalidou, C. (2026). Climatology-Anchored Residual Learning for Spatio-Temporal Traffic Forecasting.
\textit{Computers}, 15(8), 548. \url{https://doi.org/10.3390/computers15080548}.

\bibitem[Brody et al., 2022]{Brody2022}
Brody, S., Alon, U., \& Yahav, E. (2022). How Attentive are Graph Attention Networks?
\textit{International Conference on Learning Representations}. \url{https://openreview.net/forum?id=F72ximsx7C1}.

\bibitem[Cao and Wang, 2025]{Cao2025ImFCP}
Cao, R., \& Wang, D. Z. W. (2025).
ImFCP: An iterative framework for completing and predicting spatially and temporally incomplete direction-based traffic data.
\textit{Transportation Research Part C: Emerging Technologies, 177}, 105172.
\url{https://doi.org/10.1016/j.trc.2025.105172}.

\bibitem[Carrillo-González et al., 2025]{Carrillo2025Downtown}
Carrillo-González, J. G., López-Maldonado, G., Sánchez-Sánchez, K. L., \& Reyes, Y. (2025). Method to Select Variables for Estimating the Parameters of Equations That Describe Average Vehicle Travel Speed in Downtown City Areas.
\textit{Sustainability}, 17(10), 4441. \url{https://doi.org/10.3390/su17104441}.

\bibitem[Chen et al., 2024]{Chen2024SFMGTL}
Chen, K., Liang, Y., Han, J., Feng, S., Zhu, M., \& Yang, H. (2024).
Semantic-fused multi-granularity cross-city traffic prediction.
\textit{Transportation Research Part C: Emerging Technologies, 162}, 104604.
\url{https://doi.org/10.1016/j.trc.2024.104604}.

\bibitem[Chen and Guestrin, 2016]{ChenGuestrin2016}
Chen, T., \& Guestrin, C. (2016). XGBoost: A Scalable Tree Boosting System.
\textit{Proceedings of the 22nd ACM SIGKDD International Conference on Knowledge Discovery and Data Mining}, 785--794.
\url{https://doi.org/10.1145/2939672.2939785}.

\bibitem[Eichenberger et al., 2022]{Eichenberger2022Traffic4cast}
Eichenberger, C., Neun, M., Martin, H., Herruzo, P., Spanring, M., Lu, Y., Choi, S., Konyakhin, V., Lukashina, N., Shpilman, A., Wiedemann, N., Raubal, M., Wang, B., Vu, H. L., Mohajerpoor, R., Cai, C., Kim, I., Hermes, L., Melnik, A., Velioglu, R., Vieth, M., Schilling, M., Bojesomo, A., Al Marzouqi, H., Liatsis, P., Santokhi, J., Hillier, D., Yang, Y., Sarwar, J., Jordan, A., Hewage, E., Jonietz, D., Tang, F., Gruca, A., Kopp, M., Kreil, D., \& Hochreiter, S. (2022).
Traffic4cast at NeurIPS 2021 -- Temporal and spatial few-shot transfer learning in gridded geo-spatial processes.
\textit{Proceedings of the NeurIPS 2021 Competitions and Demonstrations Track}, Proceedings of Machine Learning Research, 176, 97--112.
\url{https://proceedings.mlr.press/v176/eichenberger22a.html}.

\bibitem[Guo et al., 2019]{Guo2019}
Guo, S., Lin, Y., Feng, N., Song, C., \& Wan, H. (2019).
Attention Based Spatial-Temporal Graph Convolutional Networks for Traffic Flow Forecasting.
\textit{Proceedings of the AAAI Conference on Artificial Intelligence, 33}(1), 922--929.
\url{https://doi.org/10.1609/aaai.v33i01.3301922}.

\bibitem[Hadry et al., 2025]{Hadry2025Hold}
Hadry, M., Bauer, A., Leppich, R., Lesch, V., \& Kounev, S. (2025).
Telling fortunes? Evaluation of traffic forecasting models using traffic and context features.
\textit{Applied Intelligence, 55}, 755. \url{https://doi.org/10.1007/s10489-025-06565-4}.

\bibitem[Heinze et al., 2016]{Heinze2016SpeedTransfer}
Heinze, C., Leodolter, M., Koller, H., \& Bauer, D. (2016).
Transferring urban traveling speed model fits across cities.
\textit{European Transport Research Review, 8}, 19.
\url{https://doi.org/10.1007/s12544-016-0206-8}.

\bibitem[Hochreiter and Schmidhuber, 1997]{Hochreiter1997}
Hochreiter, S., \& Schmidhuber, J. (1997). Long Short-Term Memory.
\textit{Neural Computation}, 9(8), 1735--1780. \url{https://doi.org/10.1162/neco.1997.9.8.1735}.

\bibitem[Hyndman and Koehler, 2006]{Hyndman2006Accuracy}
Hyndman, R. J., \& Koehler, A. B. (2006).
Another look at measures of forecast accuracy.
\textit{International Journal of Forecasting, 22}(4), 679--688. \url{https://doi.org/10.1016/j.ijforecast.2006.03.001}.

\bibitem[Jin et al., 2022]{Jin2022}
Jin, Y., Chen, K., \& Yang, Q. (2022). Selective Cross-City Transfer Learning for Traffic Prediction via Source City Region Re-Weighting.
\textit{Proceedings of the 28th ACM SIGKDD Conference on Knowledge Discovery and Data Mining}, 731--741. \url{https://doi.org/10.1145/3534678.3539250}.

\bibitem[Keller et al., 2020]{Keller2020Rural}
Keller, S., Gabriel, R., \& Guth, J. (2020). Machine Learning Framework for the Estimation of Average Speed in Rural Road Networks with OpenStreetMap Data.
\textit{ISPRS International Journal of Geo-Information}, 9(11), 638. \url{https://doi.org/10.3390/ijgi9110638}.

\bibitem[Li et al., 2018]{Li2018}
Li, Y., Yu, R., Shahabi, C., \& Liu, Y. (2018). Diffusion Convolutional Recurrent Neural Network: Data-Driven Traffic Forecasting.
\textit{International Conference on Learning Representations}. \url{https://openreview.net/forum?id=SJiHXGWAZ}.

\bibitem[Li et al., 2024]{Li2024}
Li, Z., Xia, L., Xu, Y., \& Huang, C. (2024).
FlashST: A simple and universal prompt-tuning framework for traffic prediction.
\textit{Proceedings of the 41st International Conference on Machine Learning}, Proceedings of Machine Learning Research, 235, 28978--28988.
\url{https://proceedings.mlr.press/v235/li24bw.html}.

\bibitem[Lu et al.(2026)]{lu2026utech} Lu, D., Yazdiani, A., Avci, C., Closs, C., Tayarani, M., \& Gao, H. O. (2026). Urban transportation, environment, and community health for New York City (UTECH-NYC). \textit{Transportation Research Part D: Transport and Environment}, \textit{161}, 105628.

\bibitem[Ludwig et al., 2023]{Ludwig2023ORS}
Ludwig, C., Psotta, J., Buch, A., Kolaxidis, N., Fendrich, S., Zia, M., F\"urle, J., Rousell, A., \& Zipf, A. (2023).
Traffic speed modelling to improve travel time estimation in openrouteservice.
\textit{The International Archives of the Photogrammetry, Remote Sensing and Spatial Information Sciences, XLVIII-4/W7-2023}, 109--116.
\url{https://doi.org/10.5194/isprs-archives-XLVIII-4-W7-2023-109-2023}.

\bibitem[Mahajan et al., 2023]{Mahajan2023}
Mahajan, V., Cantelmo, G., Rothfeld, R., \& Antoniou, C. (2023). Predicting network flows from speeds using open data and transfer learning.
\textit{IET Intelligent Transport Systems}, 17(4), 804--824. \url{https://doi.org/10.1049/itr2.12305}.

\bibitem[Mallick et al., 2021]{Mallick2021TLDCRNN}
Mallick, T., Balaprakash, P., Rask, E., \& Macfarlane, J. (2021).
Transfer learning with graph neural networks for short-term highway traffic forecasting.
\textit{2020 25th International Conference on Pattern Recognition (ICPR)}, 10367--10374.
\url{https://doi.org/10.1109/ICPR48806.2021.9413270}.

\bibitem[Nesa and Yoon, 2024]{Nesa2024}
Nesa, M., \& Yoon, Y. (2024). Speed prediction and nearby road impact analysis using machine learning and ensemble of explainable AI techniques.
\textit{Scientific Reports}, 14, 25208. \url{https://doi.org/10.1038/s41598-024-74545-8}.

\bibitem[Nie et al., 2023]{Nie2023Kriging}
Nie, T., Qin, G., Wang, Y., \& Sun, J. (2023). Correlating sparse sensing for large-scale traffic speed estimation: A Laplacian-enhanced low-rank tensor kriging approach.
\textit{Transportation Research Part C: Emerging Technologies}, 152, 104190. \url{https://doi.org/10.1016/j.trc.2023.104190}.

\bibitem[Roberts et al., 2017]{Roberts2017CV}
Roberts, D. R., Bahn, V., Ciuti, S., Boyce, M. S., Elith, J., Guillera-Arroita, G., Hauenstein, S., Lahoz-Monfort, J. J., Schr{\"o}der, B., Thuiller, W., Warton, D. I., Wintle, B. A., Hartig, F., \& Dormann, C. F. (2017).
Cross-validation strategies for data with temporal, spatial, hierarchical, or phylogenetic structure.
\textit{Ecography, 40}(8), 913--929. \url{https://doi.org/10.1111/ecog.02881}.

\bibitem[Shao et al., 2022]{Shao2022STID}
Shao, Z., Zhang, Z., Wang, F., Wei, W., \& Xu, Y. (2022).
Spatial-Temporal Identity: A Simple yet Effective Baseline for Multivariate Time Series Forecasting.
\textit{Proceedings of the 31st ACM International Conference on Information and Knowledge Management}, 4454--4458. \url{https://doi.org/10.1145/3511808.3557702}.

\bibitem[Shin et al., 2026]{Shin2026GTEGC}
Shin, Y., Ma, W., \& Menendez, M. (2026).
A data-driven end-to-end framework for traffic estimation with cross-network generalization.
\textit{Transportation Research Part C: Emerging Technologies, 191}, 105816.
\url{https://doi.org/10.1016/j.trc.2026.105816}.

\bibitem[Tang et al., 2026]{Tang2026SpeedClasses}
Tang, S., Randhawa, S., Rui, J., Ludwig, C., Knoblauch, S., Hatfield, C., \& Zipf, A. (2026). Estimating road speed classes: Integrating OpenStreetMap and Street View imagery for missing data imputation.
\textit{Computers, Environment and Urban Systems}, 125, 102392. \url{https://doi.org/10.1016/j.compenvurbsys.2025.102392}.

\bibitem[Wang et al., 2023]{Wang2023DomainGeneralization}
Wang, J., Lan, C., Liu, C., Ouyang, Y., Qin, T., Lu, W., Chen, Y., Zeng, W., \& Yu, P. S. (2023).
Generalizing to Unseen Domains: A Survey on Domain Generalization.
\textit{IEEE Transactions on Knowledge and Data Engineering, 35}(8), 8052--8072.
\url{https://doi.org/10.1109/TKDE.2022.3178128}.

\bibitem[Wang et al., 2019]{Wang2019CrossCity}
Wang, L., Geng, X., Ma, X., Liu, F., \& Yang, Q. (2019).
Cross-city transfer learning for deep spatio-temporal prediction.
\textit{Proceedings of the Twenty-Eighth International Joint Conference on Artificial Intelligence}, 1893--1899.
\url{https://doi.org/10.24963/ijcai.2019/262}.

\bibitem[Workman and Jacobs, 2020]{Workman2020Imagery}
Workman, S., \& Jacobs, N. (2020). Dynamic traffic modeling from overhead imagery.
\textit{2020 IEEE/CVF Conference on Computer Vision and Pattern Recognition}, 12312--12321.
\url{https://doi.org/10.1109/CVPR42600.2020.01233}.

\bibitem[Wu et al., 2019]{Wu2019}
Wu, Z., Pan, S., Long, G., Jiang, J., \& Zhang, C. (2019). Graph WaveNet for Deep Spatial-Temporal Graph Modeling.
\textit{Proceedings of the Twenty-Eighth International Joint Conference on Artificial Intelligence}, 1907--1913. \url{https://doi.org/10.24963/ijcai.2019/264}.

\bibitem[Xu et al., 2024]{Xu2024}
Xu, X., Zheng, Z., Hu, Z., Feng, K., \& Ma, W. (2024).
A unified dataset for the city-scale traffic assignment model in 20 U.S. cities.
\textit{Scientific Data, 11}, 325.
\url{https://doi.org/10.1038/s41597-024-03149-8}.

\bibitem[Yao et al., 2019]{Yao2019}
Yao, H., Liu, Y., Wei, Y., Tang, X., \& Li, Z. (2019). Learning from Multiple Cities: A Meta-Learning Approach for Spatial-Temporal Prediction.
\textit{Proceedings of the 2019 World Wide Web Conference (WWW '19)}, 2181--2191. \url{https://doi.org/10.1145/3308558.3313577}.

\bibitem[Yu et al., 2018]{Yu2018}
Yu, B., Yin, H., \& Zhu, Z. (2018). Spatio-Temporal Graph Convolutional Networks: A Deep Learning Framework for Traffic Forecasting.
\textit{Proceedings of the Twenty-Seventh International Joint Conference on Artificial Intelligence}, 3634--3640. \url{https://doi.org/10.24963/ijcai.2018/505}.

\bibitem[Zhang et al., 2024]{Zhang2024}
Zhang, Y., Lu, H., Liu, N., Xu, Y., Li, Q., \& Cui, L. (2024).
Personalized federated learning for cross-city traffic prediction.
\textit{Proceedings of the Thirty-Third International Joint Conference on Artificial Intelligence}, 5526--5534.
\url{https://doi.org/10.24963/ijcai.2024/611}.

\bibitem[Zhao et al., 2020]{Zhao2020}
Zhao, L., Song, Y., Zhang, C., Liu, Y., Wang, P., Lin, T., Deng, M., \& Li, H. (2020).
T-GCN: A Temporal Graph Convolutional Network for Traffic Prediction.
\textit{IEEE Transactions on Intelligent Transportation Systems, 21}(9), 3848--3858. \url{https://doi.org/10.1109/TITS.2019.2935152}.

\bibitem[Zheng et al., 2020]{Zheng2020}
Zheng, C., Fan, X., Wang, C., \& Qi, J. (2020).
GMAN: A Graph Multi-Attention Network for Traffic Prediction.
\textit{Proceedings of the AAAI Conference on Artificial Intelligence, 34}(1), 1234--1241. \url{https://doi.org/10.1609/aaai.v34i01.5477}.

\bibitem[Zhou et al., 2025]{Zhou2025MoGERNN}
Zhou, Q., Zhang, Y., Makridis, M. A., Kouvelas, A., Wang, Y., \& Hu, S. (2025).
MoGERNN: An inductive traffic predictor for unobserved locations.
\textit{Transportation Research Part C: Emerging Technologies, 174}, 105080.
\url{https://doi.org/10.1016/j.trc.2025.105080}.

\bibitem[Zhou et al., 2024]{Zhou2024Topology}
Zhou, Y., Wang, P., Dong, H., Zhang, D., Yang, D., Fu, Y., \& Wang, P. (2024).
Make Graph Neural Networks Great Again: A Generic Integration Paradigm of Topology-Free Patterns for Traffic Speed Prediction.
\textit{Proceedings of the Thirty-Third International Joint Conference on Artificial Intelligence}, 2607--2615. \url{https://doi.org/10.24963/ijcai.2024/288}.

\end{thebibliography}
\end{document}